\documentclass[journal=jctcce,manuscript=article]{achemso}
\usepackage[T1]{fontenc}
\usepackage[utf8]{inputenc}
\usepackage[english,shorthands=off]{babel}
\usepackage[version=4]{mhchem}
\usepackage[locale=US]{siunitx}
\usepackage{amsmath,amssymb}
\usepackage{graphicx}
\usepackage{booktabs}
\usepackage{xcolor}

\newcommand{\rscan}{r\textsuperscript{2}SCAN}
\newcommand{\bnrscan}{bn-r\textsuperscript{2}SCAN}
\newcommand{\rscanp}{r\textsuperscript{2}SCAN+}

\author{Veysel Çelik}
\affiliation{Department of Mathematics and Science Education, Faculty of Education, Siirt University, Siirt, Türkiye}
\email{vcelik@siirt.edu.tr}

\title{How important are the numerical settings? Comparison of modern meta-GGAs for band gap, lattice constant and molecule energies under the same protocol}

\setcitestyle{numbers,square}
\begin{document}
\begin{abstract}
New meta-generalized gradient approximations (meta-GGAs) such as \bnrscan, \rscanp\ and LAK approach hybrid
functionals in their band gaps; however, published comparisons bring together numbers obtained with different codes
and pseudopotentials. Five modern meta-GGAs were implemented and validated in libxc (\bnrscan\ and \rscanp\ for the
first time in libxc; the LAK correlation agrees to machine precision with the independent implementation in
libxc~7.1.0); these were compared in a single protocol for solids (VASP/PAW) and molecules (PySCF).
(i) Plane wave norm-conserving calculations with the same functional, geometry and $k$-mesh give on average
\SIrange{0.15}{0.30}{\electronvolt} smaller band gaps than PAW, and up to \SI{0.8}{\electronvolt} smaller in compounds
with semicore $d$ states; the deviation grows with the iso-orbital dependence of the functional and is not seen in PBE.
The nonlinear core correction (NLCC) also makes the meta-GGA energies and stresses unreliable. When the core kinetic
energy density is added consistently to the pseudopotential, this deviation drops to \SI{0.02}{\electronvolt} for \rscan\ and
to \SI{0.06}{\electronvolt} for LAK in $sp$ bonded solids. This numerical spread is
as large as the functional differences that the comparisons rank.
(ii) In the controlled protocol, no functional wins all three corners of the band gap, lattice constant and molecule
energies triangle at once: LAK and \rscanp\ are good for the gaps and for the molecules, but they give more than twice
the error of \rscan\ in the lattice constants; \rscan\ is good for the lattice constants and the molecules and weak in
the band gap.
(iii) A new functional family (D3S) is proposed within an \rscan\ type form that maps this trade-off, and a simple
stability criterion of the form $\min(1+v_\tau)\geq 0$ is derived, which explains the self-consistent field (SCF)
collapse of strongly ultra-nonlocal meta-GGAs in two-electron densities with a single orbital. In the three-objective
fit including molecules, the Pareto front passes close to \bnrscan: the best candidates preserve the \bnrscan\ level of
the band gap while reducing the atomization error by only \SI{0.7}{kcal/mol} and remaining 0.1\% behind in the lattice
constants. In this form family, the triple trade-off appears to be a fundamental limit.
\end{abstract}
\section{Introduction}
The semilocal approximations of density functional theory (DFT) give the band gaps of semiconductors and insulators
systematically too small, although they are indispensable in materials screening. Meta-GGAs that depend on the kinetic
energy density $\tau$ occupy a special position in this respect: within the generalized Kohn--Sham (gKS) framework,
the dependence on $\tau$ produces a nonlocal potential and transfers a part of the gap directly to the Kohn--Sham
eigenvalues, in a manner similar to the exchange derivative discontinuity \cite{Yang2016,Perdew2017}. The larger the
slope of the exchange enhancement factor with respect to the iso-orbital indicator $\alpha$, the wider the gap opens;
TASK \cite{Aschebrock2019} and mTASK \cite{Neupane2021} use this principle explicitly for the gaps, but they pay a
price in the structural properties and in the binding energies.

In the last two years, a series of functionals has been proposed aiming to soften this trade-off. LAK \cite{Lebeda2024} rearranges the sharing between the density gradient and $\tau$ of the second-order
gradient expansion and gives gaps at the HSE06 \cite{Heyd2003,Krukau2006} level and molecule energies at the SCAN \cite{Sun2015} level; however, the lattice constants are at the PBE level. \bnrscan\ \cite{Wang2026},
by fitting the interpolation function to the band gaps and the lattice constants together, establishes a balance between \rscan\ \cite{Furness2020} and LAK.
\rscanp\ \cite{Adhikari2026} opens the gaps without fitting by adding a gated $\alpha$ term in the correlation channel and preserves the molecule energies; the lattice constants, on the other hand, are noticeably
degraded. In a similar direction, it has also been proposed that the divergence in the low-density tails is removed by replacing the denominator of $\alpha$ with the Pauli kinetic energy density
\cite{Sharma2026}.

The comparisons of these functionals, on the other hand, mostly rely on placing side by side numbers calculated with different codes (all-electron BAND, VASP/PAW, Quantum ESPRESSO
with norm-conserving pseudopotentials). However, the consistent use of meta-GGAs with pseudopotentials is an open question: the pseudopotentials are usually generated with PBE and the effect of the
$\tau$-dependent potential in the core region is not controlled. A recent perspective explicitly emphasizes the necessity of a common benchmark including LAK and \bnrscan, and of consistent numerical
treatments especially for meta-GGA pseudopotentials \cite{Scuseria2026}. For this reason, it is not known whether the differences between the functionals are larger than the uncertainty arising from the
numerical settings.

In this study, this question is addressed directly. The contributions are as follows:
(1) \rscan, \bnrscan, \rscanp, LAK and the proposed D3S family are implemented in a single libxc build, and the implementations of the published functionals are validated against published data; (2) with the same functional, geometry and $k$-mesh, how much the change of the code and the pseudopotential alters the meta-GGA band gaps is measured systematically, and the relation of the difference to the core kinetic energy density is bounded directly; (3) the six functionals are compared for solids and molecules under the same protocol, with confidence intervals (CIs); (4) within an \rscan\ type form, the trade-off between the band gap, the lattice constant and the molecular energies is mapped, and the mechanism that destabilizes the self-consistent solution of the strongly ultra-nonlocal meta-GGAs is explained with a simple criterion.
\section{Computational methods}

\subsection{Functionals and their implementations}\label{sec:impl}
Six meta-GGAs are examined: \rscan\ \cite{Furness2020}, \bnrscan\ \cite{Wang2026}, \rscanp\ \cite{Adhikari2026}, LAK
\cite{Lebeda2024} and two members of the D3S family introduced in Section~\ref{sec:d3s}. All of them were evaluated
through a single library, libxc~7.0.0 \cite{Lehtola2018}; in this way each code calls the same exchange–correlation
routines at the bit level. The \rscan\ exchange (libxc identities 497/498) and the LAK exchange (342) are available in
libxc~7.0; the LAK correlation was added in libxc~7.1.0 (345) \cite{Libxc710}. The exchange and correlation of
\bnrscan, the \rscanp\ correlation and D3S are not available even in libxc~7.1.0. Since this work is based on
libxc~7.0.0, the LAK correlation was also implemented from the published working equations. Each of
these was written symbolically with SymPy \cite{Meurer2017}; C code was generated with common subexpression
elimination for the energy density and all first derivatives ($\partial/\partial\rho_\sigma$,
$\partial/\partial\sigma_{\sigma\sigma'}$, $\partial/\partial\tau_\sigma$), and these were compiled into libxc as
new functionals (identities 992--998). The adjustable parameters are given through the external parameter interface of
libxc; parameter scans do not require recompilation.

Each implementation was verified at three levels. (i) The generated C code reproduces the SymPy source at machine precision (relative difference in the energy density and in all derivatives at random points $\leq 10^{-13}$, spin-polarized and spin-unpolarized). (ii) The SymPy translation of libxc \rscan\ reproduces libxc 497/498 within $\leq 10^{-12}$; the LAK exchange written from the published working equations
\cite{Lebeda2024,LebedaThesis} reproduces libxc 342 within $10^{-11}$, and the LAK correlation written independently reproduces the libxc~7.1.0
implementation (345) within $3\times10^{-12}$ in the energy density and in all derivatives. (iii) The published
reference data are reproduced with each code: for \bnrscan, the lattice constants of GaAs, Si, SiC and C (with their method, at the zero-pressure point $P(a)=0$) are in good agreement with Ref.~\citenum{Wang2026} within \SI{0.001}{\angstrom}, and the band gaps are in agreement with Ref.~\citenum{Wang2026} within \SI{0.02}{\electronvolt} (VASP); the \rscan\ and \rscanp\
atomization energies and the mean absolute errors (MAE) of W4-17, DBH22 and BH46 are the same as those of Ref.~\citenum{Adhikari2026} within
\SI{0.01}{\kilo\cal\per\mol} (PySCF); the LAK atomization energies of \ce{CH4}, \ce{CH}, \ce{CH3}, \ce{C2H2}, \ce{HCN} and
\ce{^3CH2} are compatible with Ref.~\citenum{Lebeda2024} within \SI{0.2}{\kilo\cal\per\mol} (the remaining
difference comes from the geometry and the basis set); the LAK lattice constants of Au and Pb ($P(a)=0$; 4.252 and \SI{5.193}{\angstrom}) coincide with the LAK values of Ref.~\citenum{Wang2026}
(4.252 and \SI{5.189}{\angstrom}).

\subsection{Solids}
The solid calculations were performed with VASP~6.5.1 \cite{Kresse1996} linked to the patched libxc: the PBE PAW data
sets recommended by VASP (semicore Ga\_d, In\_d, Ge\_d, Li\_sv, Na\_pv, K\_sv, Ca\_sv, Sr\_sv, Ba\_sv, Cs\_sv, Cu\_pv, Ag\_pv, Pd\_pv,
Rh\_pv, Ti\_sv, W\_sv, Pb\_d), a plane-wave cutoff energy of \SI{520}{\electronvolt}, \texttt{PREC = Accurate}, non-spherical
PAW gradient corrections (\texttt{LASPH}), a $\Gamma$-centered $k$-mesh with \SI{0.10}{\per\angstrom} spacing and an
electronic convergence threshold of \SI{e-7}{\electronvolt}. In semiconductors and insulators the tetrahedron method with
Blöchl corrections was used, and in metals first-order Methfessel--Paxton smearing ($\sigma = \SI{0.05}{\electronvolt}$) was used;
because the stresses of the tetrahedron method are not variational. When the default iterative solver did not converge (73
calculations, mostly Ca and \ce{SrTiO3}), the calculation was repeated directly by minimization; it was verified that the
same minimum was reached (for Ca/\rscan\ and GaAs/\bnrscan\, $\Delta E < \SI{e-5}{\electronvolt}$).

The band gaps are the generalized Kohn–Sham (gKS) gaps taken as the difference between the lowest empty and the highest occupied eigenvalues on the $k$-mesh at the experimental lattice constants; in indirect-gap materials in which the conduction band minimum (CBM) lies outside the mesh (Si) this approach gives the gap $\lesssim\SI{0.01}{\electronvolt}$ larger. The equilibrium lattice constants were obtained as the $E(V)$ minimum of the total energies calculated on isotropically scaled lattice constants in 1\% steps around $\pm$2\% of the experimental value: a third-order Birch--Murnaghan equation was fitted to the five points around the discrete minimum; when fewer than two points remained on one side of the minimum, the scan was expanded with the same step. At a fixed cutoff energy the $E(V)$ minimum is not affected by the Pulay stress; the zero-pressure point of the pressure calculated at \SI{520}{\electronvolt} ($P(a)=0$, the method of the \bnrscan\ work \cite{Wang2026}), on the other hand, gives a lattice constant 0.010--\SI{0.020}{\angstrom} smaller because of the Pulay stress ($\sim$20 in Cu, $\sim$\SI{7}{kbar} in Ag). This was verified with scans repeated at \SI{900}{\electronvolt} for Cu and Ag with \rscan\ and LAK: the $E(V)$ minimum is the same within \SI{0.003}{\angstrom} of the one at \SI{520}{\electronvolt}, while the $P(a)=0$ root approaches the $E(V)$ minimum within \SI{0.003}{\angstrom} at \SI{900}{\electronvolt}. The $P(a)=0$ values are given in the Supporting Information for comparison (Table~S8--S9); apart from the alkali metals, the MAREs obtained with the two methods differ by at most 0.13\%; the three groups of functionals (\rscan, \bnrscan\ and D3S v1 0.46\%--0.59; D3S v2 0.67\%--0.72; LAK and \rscanp\
1.44\%--1.57) do not change, only the statistically indistinguishable ordering within the groups can change (Supporting Information, Section~S2). For Li and Na the meta-GGA $E(V)$ curves show reproducible kinks of a few meV that are independent of the $k$-point density, the cutoff energy and the FFT grid (Supporting Information, Fig.~S1); the lattice constants of these materials carry an uncertainty measured with differences of up to 0.05--\SI{0.09}{\angstrom} (2\%) between the two methods. For this reason, the lattice statistics are given separately with and without the alkali metals.

\subsection{Code and pseudopotential comparison}
To separate the effect of the code from the effect of the pseudopotential, the band gaps of 16 semiconductors and insulators were recalculated with Quantum ESPRESSO~7.6 \cite{Giannozzi2017}, which uses the same libxc build: (a) SG15 ONCV norm-conserving pseudopotentials
(2020 release, the most recent scalar relativistic release; no nonlinear core correction) \cite{Schlipf2015},
\SI{90}{Ry}; (b) PseudoDojo norm-conserving pseudopotentials (standard accuracy, v0.5; Te v0.4, because the v0.5 Te potential produced a spurious band inversion in ZnTe and
CdTe; with nonlinear core correction) \cite{vanSetten2018},
\SI{80}{Ry}. Both sets contain the $3d$/$4d$ states of Ga, In and Ge in the valence, like the PAW datasets. The three
setups (QE/SG15, QE/PseudoDojo, VASP/PAW) used the same geometries and the same $\Gamma$-centered $8\times8\times8$ $k$-mesh. When the cutoff energy was raised by a factor of 1.5 (135 and \SI{120}{Ry}), all 128 gaps change by an average of
\SI{0.004}{\electronvolt} and at most \SI{0.025}{\electronvolt} (LiF with PseudoDojo); this is far below the deviations that are compared here.

The energies and stresses obtained with norm-conserving pseudopotentials containing a nonlinear core correction (NLCC) are not reliable for meta-GGAs. The total energy of GaAs and \rscan\ is not variational with respect to the cutoff energy
(at 80, 120 and 160~Ry, $-369.722$, $-369.775$ and $-369.746$~Ry, respectively) and the pressure at the experimental lattice constant is \SI{-68}{kbar} instead of \SI{+6}{kbar} in VASP; when the core correction is removed, the convergence becomes monotonic again. This is attributed to the fact that the partial core density enters $n$ and $\nabla n$ but not $\tau$, and therefore the iso-orbital indicator is distorted near the core. This interpretation is consistent with a recent study showing that the density correction in meta-GGA pseudopotentials should be completed with a core kinetic energy density \cite{Gareis2026} (there the density correction is always used together with the core kinetic density) and with the addition of model core kinetic density support for norm-conserving meta-GGAs and a meta-GGA stress correction in Quantum
ESPRESSO~7.6 \cite{QE76notes}; the standard PBE pseudopotentials used here do not contain such a core $\tau$. The pseudopotential consistency problem for SCAN has been discussed before \cite{Yao2017}. Therefore all structural results in this work were calculated with PAW.

To test the effect of the core kinetic energy density directly, the Troullier--Martins pseudopotentials published by Gareis et al. \cite{Gareis2026},
which contain the core kinetic density $\tau_c$ (LDA set: Li--F, Mg--P; PBE set: C, Si), were converted to the Kleinman--Bylander form ($p$ channel local)
and were used with the meta-GGA core kinetic energy density support of Quantum~ESPRESSO \cite{QE76notes}. Two calculations were made with the same
pseudopotential, the same geometry and the same $k$-mesh: without $\tau_c$ (only the partial core density) and with $\tau_c$. Since the published $\tau_c$
was generated for real-space calculations, it is not smoothed at the core ($\tau_c(0)\approx3.5\times10^5$~Ry for Si); for the plane wave
calculation, $\tau_c$ was smoothed inside the radius at which the partial core density is smoothed ($r_\mathrm{pc}$; 0.56 for C and
\SI{1.2}{bohr} for Si), with the same $\exp(c_0+c_2r^2+c_4r^4)$ form as the partial core density (the value of $\ln\tau_c$ and its first
and second derivatives are continuous at $r_\mathrm{pc}$). In this way no additional free parameter enters; this consistency is important because
the manual choice of the smoothing radius can change the gaps at the \SI{0.1}{\electronvolt} level. The cutoff energy is \SI{200}{Ry} (the difference
with 260~Ry for C, BN and \rscan\ is below \SI{2}{meV}). To separate the intrinsic ground-state error of the pseudopotential, the PBE gap was also
calculated with the same pseudopotential and the criterion
$\delta=(E_g^\mathrm{QE}-E_g^\mathrm{VASP})_\mathrm{mGGA}-(E_g^\mathrm{QE}-E_g^\mathrm{VASP})_\mathrm{PBE}$ was used.

\subsection{Molecules}
The molecular energies were calculated with PySCF~2.8.0 \cite{Sun2020} through an interface that transfers $n$, $\nabla n$ and $\tau$ to the patched libxc.
Following Ref.~\citenum{Adhikari2026}, the def2-QZVPPD basis set, the level 6 integration grid, the restricted Kohn--Sham for closed
shells and the unrestricted for open shells, and the \SI{e-8}{Ha} self-consistency threshold were used. The reference data were taken
from GSCDB137 \cite{Liang2025}: the 200 atomization energies of W4-17 (183 single-reference, 17 multireference) and the DBH22 and BH46
barrier heights (268 reactions, 308 distinct species).

\subsection{The D3S family}\label{sec:d3s}
D3S preserves the exchange enhancement factor of the \rscan\ skeleton \cite{Furness2020} in the form
\begin{equation}
F_x(s,\bar\alpha) = \big[h_x^1(s) + f(\bar\alpha,s)\,\big(h_x^0 - h_x^1(s)\big)\big]\,g_x(s)
\end{equation}
and adds to the interpolation function a slope term that is active in the bonding regions:
\begin{equation}
f(\bar\alpha,s) = f_0(\bar\alpha) + c_D\,\bar\alpha(1-\bar\alpha)^2 e^{-b_D\bar\alpha^2}\, w(s).
\label{eq:d3s}
\end{equation}
The additional term is zero at $\bar\alpha=0$ and $\bar\alpha=1$, and its derivative at $\bar\alpha=1$ is also zero; therefore the single-orbital and
uniform-gas limits and the second-order gradient expansion remain exactly the same as in the base functional, and the change appears at the fourth and higher orders. This differs from LAK, which changes the slope at second order \cite{Lebeda2024};
the idea of a higher-order correction without touching the second order has also been used for \rscan\ in r\textsuperscript{4}SCAN \cite{Furness2022}. In a previous trial, the form $\Delta(\bar\alpha)\propto\bar\alpha(1-\bar\alpha)$ made singular the term that corrects the gradient expansion of \rscan\ because it changed $f'(1)$; Eq.~\ref{eq:d3s} prevents this problem by its structure. The weight $w(s)=1+\kappa(1-e^{-s^2/s_w^2})$ adjusts how the slope depends on the reduced gradient.

In the first version (D3S v1), $f_0$ is the interpolation function of \bnrscan, the correlation is the \bnrscan\ correlation, and five parameters
($c_D, b_D, \kappa, s_w, k_1$) were fit for two objectives: the SCBG15 band gap MAE and the LC20 lattice constant MARE (excluding Li and Na).
For each trial, the lattice constant was estimated from the pressure of a single self-consistent calculation in the experimental geometry, using a surrogate shifted to the full $P(a)$
curve of \rscan\ (the mean absolute error against the full $P(a)=0$ root of \bnrscan\ is \SI{0.004}{\angstrom}). The constraints are:
the local Lieb--Oxford bound $F_x\leq 1.804$, $F_x\geq 0$, and an upper bound for $\partial^2F_x/\partial\bar\alpha^2$.
The optimization was carried out in 120 trials with the multi-objective tree-structured Parzen estimator (TPE) of Optuna; the candidates selected from the Pareto front were verified with full $E(V)$ scans.

The second version (D3S v2) is based on the lessons discussed in Section~\ref{sec:tradeoff}: $f_0$ is a continuous mixture of the \rscan\ and \bnrscan\
interpolations ($\beta\in[0,1]$; the term correcting the gradient expansion is set consistently with $f'(1)$ of the mixture), the gradient term is damped at large $s$ by
$g_t(s)=1-e^{-(5/s)^2}$, and the correlation is the \rscan/\bnrscan\ correlation mixed with the same $\beta$, scaled by the
\rscanp\ gate of \cite{Adhikari2026}:
\begin{equation}
\varepsilon_c = \big[(1-\beta)\,\varepsilon_c^{\rm r^2SCAN} + \beta\,\varepsilon_c^{\rm bn}\big]
\big[1 - c_p\,\bar r_s\, g(\alpha)\, P_c(\bar\alpha)\big].
\end{equation}
\rscan, \bnrscan\ and \rscanp\ are special cases of this form, and their libxc counterparts are reproduced within $10^{-13}$. The fit is three-objective (band gap, lattice constant including the alkali metals, and the atomization energy of 22 small molecules from W4-17) and
includes the stability criterion of Section~\ref{sec:tradeoff} ($\min(1+v_\tau)\geq0$), the Lieb--Oxford bound and the
$F_x\geq0$ condition as constraints. The seven parameters ($\beta$, $c_D$, $b_D$, $\kappa$, $s_w$, $k_1$, $c_p$) were fit in 120 trials with the same Optuna
settings; the first five trials were started from the points corresponding to \rscan, \bnrscan, an \rscanp-like point, v1 \#93 and one intermediate point. The molecules were calculated with the def2-TZVPP basis set. The three candidates closest to the target box were verified with full $E(V)$
scans, the T1 test set and the full molecule set of 308 species.

\subsection{Statistics}
The MAEs are given with 95\% confidence intervals (CI) obtained by 20\,000 bootstrap resamplings over the materials or reactions. The differences between two functionals were evaluated with the paired bootstrap of the per-system absolute errors and with the
Wilcoxon signed-rank test; a difference was accepted as significant only when the 95\% interval of the paired difference did not include zero.
\section{Results}

\subsection{Numerical uncertainty is as large as the functional differences}\label{sec:numerics}
\begin{figure}
  \includegraphics[width=\columnwidth]{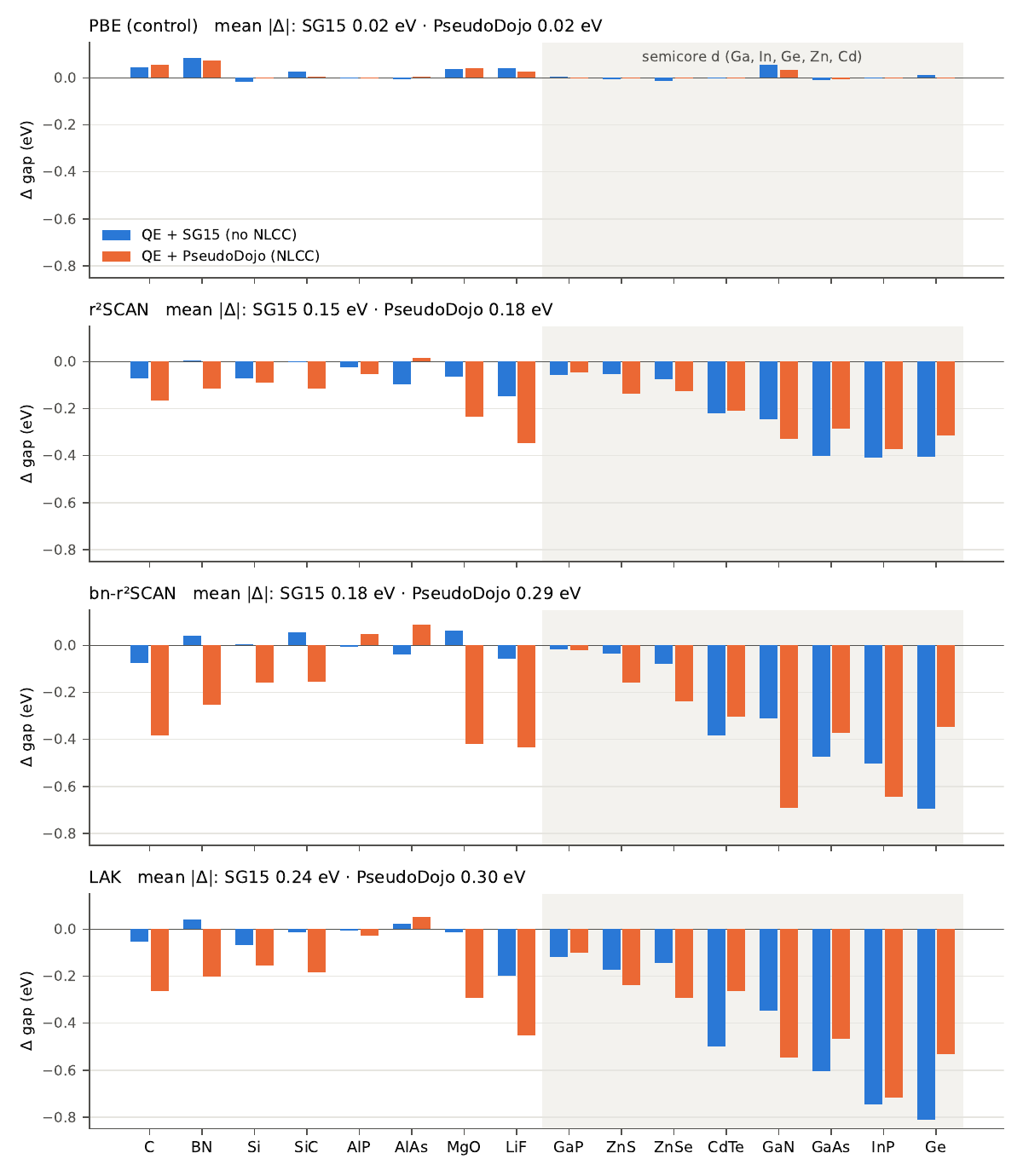}
  \caption{Band-gap differences between plane-wave norm-conserving calculations (Quantum ESPRESSO) and PAW calculations
  (VASP) for the same functional, geometry (experimental lattice constants) and $\Gamma$-centred $8\times8\times8$
  $k$-mesh. Blue: SG15 ONCV pseudopotentials (no nonlinear core correction); orange: PseudoDojo (with nonlinear core
  correction). The shaded region contains compounds with semicore $d$ states (Ga, In, Ge, Zn, Cd). Panel titles give the
  mean absolute difference over all 16 materials. PBE (top) is a control in which all setups agree.}
  \label{fig:codes}
\end{figure}

Fig.~\ref{fig:codes} compares the band gaps obtained in three setups with the same functional, geometry and $k$-mesh.
In PBE the setups agree within an average of \SI{0.02}{\electronvolt} (at most \SI{0.08}{\electronvolt}); this shows that the setups
are equivalent in other respects as well. In the meta-GGAs, on the other hand, the norm-conserving calculations give systematically
smaller band gaps than PAW. The mean absolute deviation from VASP increases together with the strength of the iso-orbital dependence: for \rscan\
0.15 (SG15) and \SI{0.18}{\electronvolt} (PseudoDojo), for \bnrscan\ 0.18 and \SI{0.29}{\electronvolt}, and for LAK 0.24 and
\SI{0.30}{\electronvolt}.

The deviations concentrate in the compounds with semicore $d$ states. For GaP, ZnS, ZnSe, CdTe, GaN, GaAs, InP and Ge the average
deviation is \SIrange{0.23}{0.43}{\electronvolt} and reaches \SI{0.81}{\electronvolt} with LAK for Ge; in the $sp$ bonded materials the
SG15 ranges are compatible with PAW within \SIrange{0.04}{0.06}{\electronvolt}. The PseudoDojo set, which contains the nonlinear core
correction (NLCC), deviates also in the $sp$ bonded materials (average \SIrange{0.14}{0.24}{\electronvolt}; up to \SI{0.45}{\electronvolt}
with LAK for LiF). Accordingly, the core correction affects not only the total energies but also the meta-GGA band gaps.

An all-electron reference exists for LAK: for GaAs, Ref.~\citenum{Lebeda2024} gives \SI{1.57}{\electronvolt} (BAND,
scalar relativistic); in this work VASP/PAW gives \SI{1.48}{\electronvolt} and QE/SG15 gives \SI{0.88}{\electronvolt}
gives. PAW is much closer to the all-electron result. The source of the norm-conserving gap is most probably the missing core
kinetic energy density. With standard pseudopotentials only the valence $\tau$ is calculated; the meta-GGA can see the core
region through the iso-orbital indicator as having fewer electrons than in reality, even as single-orbital.
Gareis et al. \cite{Gareis2026} showed that in finite systems this effect leads to errors of about \SI{0.25}{\electronvolt} in the
HOMO--LUMO gap for TASK and up to \SI{0.36}{\electronvolt} in the eigenvalues for \rscan\ and that when the core kinetic
density is added to the pseudopotential the errors fall below \SI{0.1}{\electronvolt}; according to the same study, whether the
pseudopotential was generated with LDA or PBE is unimportant (less than \SI{0.005}{\electronvolt}).
A similar sign had been seen earlier in solids as well: Yao and Kanai \cite{Yao2017} reported that the SCAN gap of Ge is
\SI{0.57}{\electronvolt} with a pseudopotential generated with SCAN and \SI{0.19}{\electronvolt} with a PBE pseudopotential.
The present results make these observations systematic for crystals: the effect grows together with the iso-orbital dependence
and reaches its largest value in the compounds with semicore $d$ states. The deviation of the core-corrected PseudoDojo set also
in the $sp$ materials is consistent with the core density being added to $n$ but not to $\tau$, which disturbs the indicator
as well.

This interpretation was tested directly (Table~\ref{tab:tauc}). When the same Gareis pseudopotential is used without $\tau_c$, the \rscan\ gaps of the five $sp$
materials (C, Si, SiC, BN, AlP) deviate from the VASP values by an average of \SI{0.06}{\electronvolt} after the PBE base error of the pseudopotential is
subtracted (\SI{+0.11}{\electronvolt} in C); when $\tau_c$ is added the deviation falls to \SI{0.02}{\electronvolt} and stays below
\SI{0.04}{\electronvolt} in every material. The C and Si pseudopotentials generated with PBE (C, Si, SiC) give the same
result (\SI{0.06}{} $\rightarrow$ \SI{0.01}{\electronvolt}). In \bnrscan\ and LAK the correction is in the same
direction but smaller (0.08~$\rightarrow$~0.04 and 0.11~$\rightarrow$~\SI{0.06}{\electronvolt}); in functionals with a strong iso-orbital
dependence the smoothed inner part of $\tau_c$ may also gain importance. A noteworthy point is that the sign of the error
arising from the missing $\tau_c$ depends on the pseudopotential: for C the \rscan\ gap comes out larger than the VASP value with the Gareis
pseudopotential and smaller with PseudoDojo. Accordingly, the deviation of a single norm-conserving set cannot be attributed
directly to $\tau_c$; what can be shown is that when $\tau_c$ is added consistently, the plane wave, norm-conserving and PAW
gaps agree within \SI{0.02}{\electronvolt}. In pseudopotentials with large cores (Mg: $2p$, Li: $1s$
in the core) $\tau_c$ reduces the error but does not remove it: for MgO, $\delta$ falls from \SI{-0.55}{\electronvolt} to
\SI{-0.31}{\electronvolt} at converged values at \SI{330}{Ry}; the LiF gap, on the other hand, still changes by
\SI{0.15}{\electronvolt} when the cutoff energy is raised from \SI{330}{Ry} to \SI{400}{Ry}. In such atoms the semicore
states have to be taken into the valence.

\begin{table}
\caption{Effect of the core kinetic energy density $\tau_c$ on QE band gaps (Gareis et al.\ LDA pseudopotentials, KB form, $\ell_\mathrm{loc}=1$, 200~Ry, $8^3$ $\Gamma$-centered mesh). $\delta = (E_g^\mathrm{QE}-E_g^\mathrm{VASP})_\mathrm{mGGA} - (E_g^\mathrm{QE}-E_g^\mathrm{VASP})_\mathrm{PBE}$ (eV); the PBE term removes the pseudopotential baseline.}
\label{tab:tauc}
\begin{tabular}{llrrr}
\hline
Functional & Solid & $E_g^\mathrm{VASP}$ & $\delta$ (no $\tau_c$) & $\delta$ ($\tau_c$) \\
\hline
r$^2$SCAN & C & 4.32 & +0.11 & -0.02 \\
r$^2$SCAN & Si & 0.81 & +0.01 & -0.01 \\
r$^2$SCAN & SiC & 1.73 & +0.06 & +0.00 \\
r$^2$SCAN & BN & 4.98 & +0.07 & -0.04 \\
r$^2$SCAN & AlP & 1.91 & +0.03 & -0.01 \\
\multicolumn{3}{l}{\quad MAD} & 0.06 & 0.02 \\ \hline
bn-r$^2$SCAN & C & 4.71 & +0.06 & -0.08 \\
bn-r$^2$SCAN & Si & 1.09 & +0.01 & +0.00 \\
bn-r$^2$SCAN & SiC & 1.86 & +0.08 & -0.04 \\
bn-r$^2$SCAN & BN & 5.23 & +0.12 & -0.05 \\
bn-r$^2$SCAN & AlP & 2.16 & +0.13 & +0.02 \\
\multicolumn{3}{l}{\quad MAD} & 0.08 & 0.04 \\ \hline
LAK & C & 4.73 & +0.21 & -0.10 \\
LAK & Si & 1.19 & +0.02 & -0.03 \\
LAK & SiC & 2.19 & +0.08 & -0.07 \\
LAK & BN & 5.49 & +0.14 & -0.09 \\
LAK & AlP & 2.37 & +0.08 & -0.00 \\
\multicolumn{3}{l}{\quad MAD} & 0.11 & 0.06 \\ \hline
\end{tabular}
\end{table}

This numerical spread is of the same magnitude as the functional differences listed by the published comparisons. In VASP, the band gaps of \bnrscan\
and LAK differ by \SIrange{0.1}{0.3}{\electronvolt} for most of the materials, while changing the code shifts the band gaps of the $d$-electron
compounds by more than \SI{0.4}{\electronvolt}. The same effect is also seen in the literature: the SCBG15 MAE of \rscanp\ is
\SI{0.39}{\electronvolt} in the original QE/SG15 implementation \cite{Adhikari2026}, while in the PAW calculations of this work it is
\SI{0.24}{\electronvolt}; the \rscan\ band gap of GaAs varies between \SI{0.60}{\electronvolt} (QE/SG15 \cite{Adhikari2026}),
\SI{0.72}{\electronvolt} (QE/PseudoDojo) and \SI{1.00}{\electronvolt} (VASP/PAW; \SI{0.997}{\electronvolt} in
Ref.~\citenum{Wang2026}). A comparison of meta-GGA band gaps between publications is therefore meaningful only when the code and the
pseudization match. Borlido et al. \cite{Borlido2020} compared the pseudopotential and all-electron band gaps of 473 solids with model
potentials such as LDA, the GGAs and mBJ and found typical differences of $\sim$\SI{0.1}{\electronvolt}; however, the meta-GGA energy
functionals (HLE17, TASK) were not supported in a self-consistent way in the reference all-electron code, and the hybrids were left out of
this comparison because of their cost. The results show that the deviation grows with the iso-orbital dependence in the meta-GGAs and
reaches several times this typical value in the compounds with semicore $d$ states.

\subsection{Comparison under the same protocol}\label{sec:bench}
Table~\ref{tab:bench} summarizes the results of the six functionals under the same protocol with 95

First, all functionals except \rscan\ are at a similar level in the band gaps. In SCBG15, LAK gives the best
result with \SI{0.19}{\electronvolt} and reproduces the all-electron value (\SI{0.18}{\electronvolt}
\cite{Lebeda2024}); \rscanp\ (0.24), D3S \#93 (0.26), \bnrscan\ (0.28) and D3S \#90 (0.29) follow this.
\rscan\ (0.52) is significantly worse than all of them. In the paired tests, LAK is significantly better than
\bnrscan\ and the two D3S candidates (difference 0.07--\SI{0.10}{\electronvolt}), and cannot be distinguished from
\rscanp; the remaining differences are either not significant or smaller than \SI{0.04}{\electronvolt}. In the test set
as well, LAK is the best (0.49) and \rscan\ the worst (\SI{0.67}{\electronvolt}); the four functionals in between
cannot be distinguished from one another with 0.54--\SI{0.56}{\electronvolt}.

Second, in the lattice constants the functionals split into two groups. \rscan, \bnrscan\ and the two D3S candidates give errors of
\SIrange{0.55}{0.65}{\percent} in LC20 (\SIrange{0.46}{0.58}{\percent} without the alkali metals) and the differences between them are not statistically significant (in LC20 the confidence intervals (CI) of the paired
differences contain zero, $p>0.2$; without the alkali metals only the 0.13\% superiority of D3S \#93 over \bnrscan\ is significant). LAK and \rscanp\ give errors two to three times larger than this; both
of them expand the lattice noticeably in the simple metals, in the heavy elements and in the ionic dopants (\rscanp\ Sr, Ba and K by
4--7\%, Cs by 10\%; LAK Ag, Au and Pb by 5--6\%). In the test set, when the alkali metals are excluded, D3S \#90 and \rscan\ give the lowest error.

Third, in the molecular energies the ordering reverses. In the W4-17 atomization energies \rscan, LAK and \rscanp\
are at the same level with \SIrange{3.6}{3.7}{\kilo\cal\per\mol}; \bnrscan\ (6.4) and the two D3S candidates (7.7--7.9) are
considerably worse. In the multireference molecules and in the barrier heights, \rscan\ is the weakest and \rscanp\ is among the best. These trends are consistent with the results reported for each functional in its own paper with different sets: \bnrscan\ increases the atomization error on W4-11 compared to \rscan\ (from 3.8 to \SI{5.6}{\kilo\cal\per\mol}) and improves the barriers \cite{Wang2026}; LAK is at the \rscan\ level for the basic properties in GMTKN55 \cite{Goerigk2017} and better in the other subcategories including the barriers \cite{Lebeda2025,LebedaThesis}; the W4-17, DBH22 and BH46 results of \rscanp\ were reproduced exactly \cite{Adhikari2026}. Since the DBH22 and BH46 subsets of GSCDB137 were derived from BH76, and W4-17 from an extension that encompasses W4-11,
these results are not an independent external validation; the contribution of this work is the evaluation of the six functionals under the same
protocol with the updated references.

These three observations together show that no functional wins all three corners of the band gap, lattice constant and
molecular energy triangle at once: LAK and \rscanp\ are good in the band gaps and the molecules, \rscan\ in the lattice
constants and the molecules, and D3S in the band gaps and the lattice constants; \bnrscan\ is in the middle. The fitted
(\bnrscan, D3S) and unfitted (\rscanp, LAK) approaches settle on different edges of this triangle.

\begin{table*}
\caption{Mean absolute errors with 95\% bootstrap confidence intervals (in brackets) for the six functionals in a single protocol (VASP/PAW for solids, PySCF def2-QZVPPD for molecules). Lattice errors are relative (MARE). Molecular values in kcal/mol. The best value in each row among complete sets is in bold. Significance of differences is assessed with paired tests on per-system errors (see Statistics), not from the overlap of these marginal intervals. \# denotes the number of systems when smaller than the full set: for D3S\,\#90 the self-consistent solution for H$_2$ collapses (Table~\ref{tab:stab}), so reactions containing H$_2$ are omitted; on the same reduced subsets the other functionals' MAEs change by at most 0.5~kcal/mol, and D3S\,\#90 remains the lowest on both barrier sets.}
\label{tab:bench}
\small
\setlength{\tabcolsep}{4pt}
\begin{tabular}{lcccccc}
\toprule
 & r\textsuperscript{2}SCAN & bn-r\textsuperscript{2}SCAN & r\textsuperscript{2}SCAN+ & LAK & D3S\,\#90 & D3S\,\#93 \\
\midrule
SCBG15 gap (eV) & 0.52 & 0.28 & 0.24 & \textbf{0.19} & 0.29 & 0.26 \\
 & {\scriptsize[0.41, 0.65]} & {\scriptsize[0.18, 0.40]} & {\scriptsize[0.17, 0.32]} & {\scriptsize[0.11, 0.28]} & {\scriptsize[0.18, 0.42]} & {\scriptsize[0.16, 0.37]} \\[2pt]
LC20 lattice (\%) & 0.59 & 0.65 & 1.64 & 1.47 & \textbf{0.55} & 0.56 \\
 & {\scriptsize[0.42, 0.78]} & {\scriptsize[0.39, 0.94]} & {\scriptsize[1.12, 2.27]} & {\scriptsize[0.97, 2.07]} & {\scriptsize[0.32, 0.83]} & {\scriptsize[0.31, 0.86]} \\[2pt]
\quad without alkali metals & 0.58 & 0.58 & 1.57 & 1.52 & 0.48 & \textbf{0.46} \\
 & {\scriptsize[0.42, 0.77]} & {\scriptsize[0.33, 0.89]} & {\scriptsize[1.00, 2.26]} & {\scriptsize[0.96, 2.17]} & {\scriptsize[0.27, 0.75]} & {\scriptsize[0.24, 0.74]} \\[2pt]
Test gap (eV) & 0.67 & 0.56 & 0.55 & \textbf{0.49} & 0.54 & 0.54 \\
 & {\scriptsize[0.33, 1.03]} & {\scriptsize[0.30, 0.86]} & {\scriptsize[0.26, 0.84]} & {\scriptsize[0.25, 0.73]} & {\scriptsize[0.27, 0.85]} & {\scriptsize[0.32, 0.82]} \\[2pt]
Test lattice, no alkali (\%) & 0.58 & 0.84 & 1.36 & 1.91 & \textbf{0.53} & 0.68 \\
 & {\scriptsize[0.25, 0.96]} & {\scriptsize[0.46, 1.28]} & {\scriptsize[0.86, 1.91]} & {\scriptsize[0.95, 3.05]} & {\scriptsize[0.36, 0.71]} & {\scriptsize[0.42, 0.98]} \\[2pt]
W4-17 TAE, single-ref. & \textbf{3.6} & 6.4 & 3.7 & 3.6 & 7.7$^{\#182}$ & 7.9 \\
 & {\scriptsize[3.2, 4.1]} & {\scriptsize[5.6, 7.3]} & {\scriptsize[3.3, 4.2]} & {\scriptsize[3.2, 4.1]} & {\scriptsize[6.6, 8.9]} & {\scriptsize[7.0, 8.9]} \\[2pt]
W4-17 TAE, multiref. & 11.5 & 6.6 & \textbf{6.4} & 9.8 & 8.8 & 7.3 \\
 & {\scriptsize[8.4, 14.9]} & {\scriptsize[4.1, 10.0]} & {\scriptsize[4.0, 9.3]} & {\scriptsize[6.7, 13.5]} & {\scriptsize[5.2, 13.0]} & {\scriptsize[4.6, 10.7]} \\[2pt]
DBH22 barriers & 6.6 & 6.0 & \textbf{5.6} & 6.2 & 5.1$^{\#20}$ & 6.0 \\
 & {\scriptsize[5.0, 8.3]} & {\scriptsize[4.7, 7.4]} & {\scriptsize[4.1, 7.1]} & {\scriptsize[4.7, 7.9]} & {\scriptsize[4.0, 6.3]} & {\scriptsize[4.7, 7.5]} \\[2pt]
BH46 barriers & 7.0 & 6.1 & \textbf{5.8} & 6.2 & 5.2$^{\#40}$ & 6.2 \\
 & {\scriptsize[6.1, 7.9]} & {\scriptsize[5.2, 7.1]} & {\scriptsize[4.9, 6.8]} & {\scriptsize[5.3, 7.1]} & {\scriptsize[4.1, 6.4]} & {\scriptsize[5.2, 7.2]} \\[2pt]
\bottomrule
\end{tabular}
\end{table*}

\subsection{Gap--lattice--molecule trade-off and the D3S family}\label{sec:tradeoff}
\begin{figure}
  \includegraphics[width=\columnwidth]{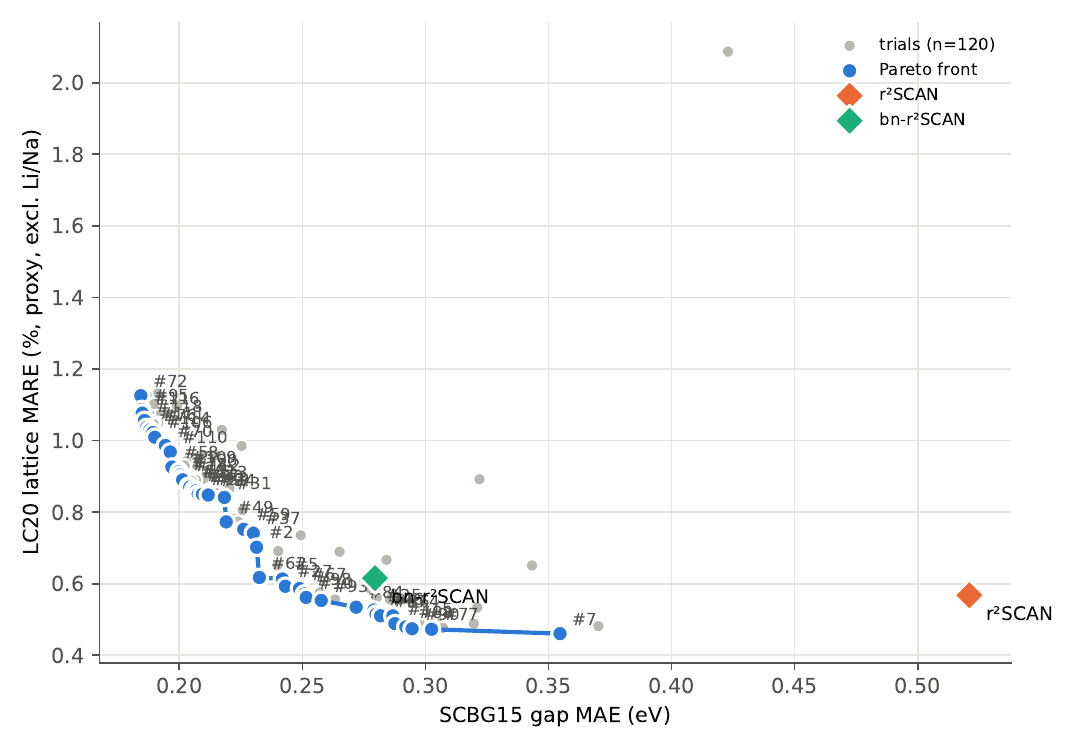}
  \caption{D3S v1 optimization: SCBG15 band-gap MAE versus LC20 lattice-constant MARE (pressure proxy, Li and Na
  excluded) for 120 trials. Blue: Pareto front. Diamonds: \rscan\ and \bnrscan\ evaluated with the same proxy.}
  \label{fig:pareto}
\end{figure}

Fig.~\ref{fig:pareto} shows the 120 trials of the D3S v1 fit in the gap and lattice error plane. The front shows that these two measures can be improved together in the \rscan\
form: compared to \bnrscan, there are candidates with a similar gap error but a smaller lattice error. The $k_1$ parameter determines this trade-off the most: in all candidates with a good lattice,
$k_1\approx0.03$--$0.05$, while in the candidates with the smallest gap it is $0.08$--$0.11$. Four candidates selected from the Pareto front were verified with full $E(V)$ scans. The gap errors do not change (the surrogate only brings the lattice constant closer); the alkali-free lattice errors, on the other hand, gathered in the range of 0.46\%--0.53\% and the differences in the surrogate became smaller (0.47\%--0.62\%). Accordingly, the surrogate candidates are placed in the correct region of the front, but the differences smaller than 0.1\% between them cannot be resolved.

The price of this gain appears in the molecules (Table~\ref{tab:bench}). \bnrscan\ already increases the atomization error by about a factor of two compared to \rscan; the additional gradient term of D3S continues this trend. On the other hand, \rscanp\ preserves the molecule energies by opening the gap with a gated term in the correlation channel. This observation directed the design of D3S v2.

\paragraph{Self-consistency stability.}
While candidate \#90 of D3S v1 works without problems in the solids, the self-consistent solution collapses in \ce{H2}; when it
struggles it reaches a positive total energy. The energy functional is correct: at the converged density of \bnrscan, \#90 gives the same energy as
\bnrscan, because in a single-orbital system $\bar\alpha\equiv0$ and the additional term is zero. The problem is in the potential. At $\bar\alpha=0$
the gradient term contributes $\partial F_x/\partial\bar\alpha = c_D\,w(s)\,(h_x^0-h_x^1)$, and since $\kappa>0$ in \#90, this contribution doubles at large $s$. $v_\tau=\partial e_{xc}/\partial\tau$, on the other hand, grows like
$n^{-1/3}\,\partial F_x/\partial\alpha$ at low density. Since in the gKS the effective kinetic operator is
$-\tfrac12\nabla\cdot(1+v_\tau)\nabla$, when $1+v_\tau<0$ in the density tails the operator becomes unbounded from below and the SCF collapses.

This mechanism gives a simple criterion: $\min(1+v_\tau)$ at the single-orbital two-electron model densities. According to Table~\ref{tab:stab}, the criterion separates the collapsing and the stable functionals clearly: in \rscan\ the margin is almost 1, in LAK 0.88, in \bnrscan\ and in D3S \#93 0.17--0.27, in \rscanp 0.01, and in the two collapsing settings $-0.5$ to $-0.6$. That LAK keeps its margin despite its strong $\alpha$ dependence originates from the $g_{\rm num}(s)$ factor that damps the $\alpha$ dependence at large $s$ \cite{Lebeda2024}; \rscanp, on the other hand, stands just above the stability limit. Since the criterion is computed within seconds, it can be used as a constraint in functional development. The positivity of the coefficient everywhere is a sufficient condition for the second-order part of the self-consistency operator to remain elliptic; the full-energy Hessian, the density response and the mixing scheme also affect convergence. Therefore, the criterion is proposed not as a general convergence theorem but as a practical diagnostic that has been verified empirically (Table~\ref{tab:stab}). The numerically poor behavior of meta-GGAs \cite{Lehtola2022} and the divergence of the iso-orbital indicator in the low-density tails \cite{Sharma2026} have been emphasized before; as far as it is known, no criterion has been proposed that connects this behavior to the sign of the gKS kinetic coefficient.

\begin{table}
\caption{gKS kinetic stability margin $\min(1+v_\tau)$ evaluated on single-orbital two-electron densities ($n\propto e^{-2\zeta r}$, $\zeta=1$ and 1.7; the smaller value is shown), and the observed self-consistent behavior for H$_2$ (def2-QZVPPD). $^a$One-sided limit $\alpha\to0^+$: LAK's $(\alpha-1)/\alpha$ factor is singular at $\alpha=0$, where libxc floors $\alpha$ and returns $v_\tau=0$ (margin 0.999); the limiting value was obtained by finite differences of $e_{xc}$.}
\label{tab:stab}
\begin{tabular}{lcl}
\toprule
Functional & $\min(1+v_\tau)$ & H$_2$ SCF \\
\midrule
r\textsuperscript{2}SCAN & 0.997 & stable \\
LAK & 0.881$^a$ & stable \\
bn-r\textsuperscript{2}SCAN & 0.265 & stable \\
D3S v1 \#93 & 0.172 & stable \\
D3S v2, \#90-like (tail-damped) & 0.165 & stable \\
r\textsuperscript{2}SCAN+ & 0.012 & stable \\
D3S v1 \#90 & -0.621 & SCF collapse (H$_2$) \\
D3S v2, aggressive ($c_D=0.8$, $\kappa=0.5$) & -0.514 & SCF collapse (H$_2$) \\
\bottomrule
\end{tabular}
\end{table}

\begin{figure}
  \includegraphics[width=\textwidth]{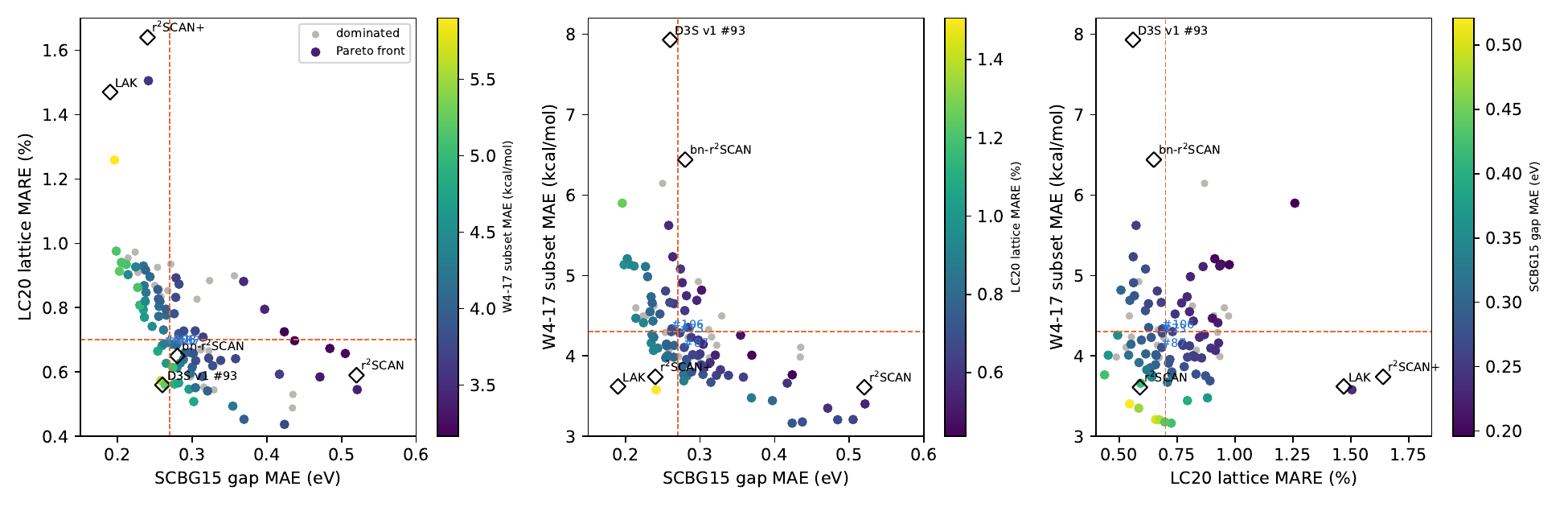}
  \caption{D3S v2 three-objective optimization (120 trials): pairwise projections of SCBG15 gap MAE, LC20 lattice MARE
  (pressure proxy) and W4-17 subset (22 molecules) atomization-energy MAE. Colored points: Pareto front, colored by the
  third objective; gray: dominated trials; dashed lines: target box. Diamonds: reference functionals evaluated with the full
  protocol (Table~\ref{tab:bench}), shown for orientation only since the subset and proxy metrics differ from the full ones.}
  \label{fig:pareto2}
\end{figure}

\paragraph{D3S v2.}
Of the 120 trials of the three-objective fit, 99 satisfied the constraints and 78 were located on the Pareto front (Fig.~\ref{fig:pareto2}).
No candidate satisfied the target box (gap $\leq$ \SI{0.27}{\electronvolt}, lattice $\leq$ 0.70\%, 22 molecules $\leq$ \SI{4.3}{kcal/mol}) completely; the three closest candidates (\#73, \#87, \#106) missed the box by only a few percent. When these candidates are fully validated (Table~\ref{tab:v2}), the picture becomes clearer. In the gaps, all three are indistinguishable from \bnrscan\ (SCBG15 0.26--\SI{0.28}{\electronvolt}; \bnrscan\ 0.28); in the lattice constants, however, they remain slightly behind (LC20 0.69\%--0.75, alkali-free 0.71\%--0.72; \bnrscan\ 0.65\% and 0.58\%; the alkali-free difference is 0.13\% and significant). In the W4-17 atomization energies there is a small but significant improvement compared to \bnrscan: \SI{5.8}{kcal/mol} for \#87 and \#106, that is \SI{0.7}{kcal/mol} [95\% GA 0.5--0.8] better than \bnrscan; but still \SI{2.2}{kcal/mol} away from the \SI{3.6}{kcal/mol} of \rscan. The subset of the 22 molecules used during the fit compressed the differences (\bnrscan--\rscan\ difference is 1.2 in the subset and \SI{2.8}{kcal/mol} in the full set); accordingly, the target that was met in the subset could not be satisfied in the full set. In the independent T1 set, the gaps are the same as \bnrscan\ (\SI{0.56}{\electronvolt}), while the lattice constants are slightly worse (0.90\%--0.95 compared to 0.84\%).

The selected parameters show the reason for the result. In all three candidates the mixing is very close to \bnrscan\ ($\beta=0.93$--$0.96$),
while the slope coefficient in v1 has changed sign ($c_D\approx-0.1$): the molecule target tries to recover the
$\bar\alpha$ window that opens the gap, whereas the gap target preserves the \bnrscan\ interpolation. The \rscanp\ gate also remains small
($c_p=0.02$--0.16). That is, in this form family the Pareto front of the three targets passes very close to \bnrscan; the small gain of v1
in the lattice (0.46\%--0.48\% alkali-free compared to 0.58\%) is obtained only at the price of the molecule error, while the molecule gain of v2 is obtained by giving up the lattice gain.
The stability constraint was satisfied in all candidates (margin 0.11--0.31) and no self-consistency problem was seen in any of the 308 species. As a
result, a single \rscan\ type trade-off based on the (s, $\bar\alpha$) dependence cannot move the gap, lattice and molecule
energies beyond \bnrscan\ at the same time; to break the three-way trade-off an additional component is required (for example
a strong correlation channel as in \rscanp\ or LAK, or the density Laplacian).

\begin{table}
\caption{Full validation of the three D3S v2 candidates closest to the target box, compared with their parent
functionals under the same protocol (VASP/PAW; PySCF def2-QZVPPD, as in Table~\ref{tab:bench}; the fit itself used def2-TZVPP). Lattice constants from full $E(V)$ scans (all 20 LC20
solids, alkali metals included). T1: held-out test set (6 gaps; 11 lattice constants, alkali metals excluded as in Table~\ref{tab:bench}). MR: multireference subset.
Last column: stability margin $\min(1+v_\tau)$.}
\label{tab:v2}
\begin{tabular}{lccccccc}
\toprule
 & SCBG15 & LC20 & T1 gap & T1 latt. & W4-17 & W4-17 & margin \\
 & (eV) & (\%) & (eV) & (\%) & nonMR & MR & \\
\midrule
r\textsuperscript{2}SCAN & 0.52 & 0.59 & 0.67 & 0.58 & 3.61 & 11.53 & 0.997 \\
bn-r\textsuperscript{2}SCAN & 0.28 & 0.65 & 0.56 & 0.84 & 6.44 & 6.56 & 0.265 \\
D3S v1 \#93 & 0.26 & 0.56 & 0.54 & 0.68 & 7.93 & 7.29 & 0.172 \\
D3S v2 \#73 & 0.27 & 0.75 & 0.57 & 0.95 & 6.21 & 6.22 & 0.301 \\
D3S v2 \#87 & 0.28 & 0.73 & 0.56 & 0.95 & 5.78 & 6.04 & 0.310 \\
D3S v2 \#106 & 0.26 & 0.69 & 0.56 & 0.90 & 5.76 & 6.44 & 0.114 \\
\bottomrule
\end{tabular}

\end{table}

\section{Discussion}
\paragraph{Protocol recommendations.} The results point to several practical recommendations for meta-GGA calculations. Norm-conserving pseudopotentials that contain a nonlinear core correction (NLCC) but not the core kinetic energy density should not be used for meta-GGA energies and stresses; they also cause deviations in the band gaps. Pseudopotentials containing the core kinetic density \cite{Gareis2026} or PAW should be preferred; for $sp$-bonded crystals, the norm-conserving and PAW ranges with $\tau_c$-containing pseudopotentials agree within
\SI{0.02}{\electronvolt} for \rscan\ and 0.04--\SI{0.06}{\electronvolt} for \bnrscan\ and LAK (Table~\ref{tab:tauc}); sets with $\tau_c$ that keep the semicore $d$ states in valence do not yet exist and are a natural next step for these compounds, where the largest deviations are seen. Since the meta-GGA gaps in compounds with semicore $d$ states can be more than \SI{0.3}{\electronvolt} sensitive to the code and the pseudization, the code and the pseudopotential should be stated explicitly when published values are compared and, if possible, recalculated with the same setup. The lattice constants should be taken from the $E(V)$ minimum, which is not affected by Pulay stress at a fixed cutoff energy: at \SI{520}{\electronvolt} the zero-pressure point gives a lattice 0.01--\SI{0.02}{\angstrom} smaller for Cu and Ag. In the alkali metals, on the other hand, the kinks in the meta-GGA $E(V)$ curves add an uncertainty of 0.05--\SI{0.09}{\angstrom} (up to 2

\paragraph{Fitted and unfitted approaches.} \bnrscan\ and D3S were fitted to the solid data; \rscanp\ and LAK are
unfitted. Under the same protocol, the unfitted functionals are better for the molecular energies, while the fitted ones are better for the
lattice constants. This shows that the choice of the fit data directly determines the position of the functional in the triangle;
this is the reason why the molecules were added to the fit objective in D3S v2.

\paragraph{Limitations.} The spin--orbit interaction was not included in this work; in compounds containing Te and Sb it can affect the gaps by up to \SI{0.3}{\electronvolt} \cite{LebedaThesis}. Magnetic and strongly correlated systems (MnO, NiO) and low-symmetry structures were left for a subsequent study. When the gKS gaps are compared with the quasiparticle gaps, the zero-point corrections must also be taken into account.

\section{Conclusion}
Six modern meta-GGAs were compared for solids and molecules in a single protocol. Four results stand out.
First, the numerical uncertainty of the meta-GGA band gaps is of the order of the functional differences: for the same functional, geometry
and $k$-mesh, the norm-conserving plane wave and PAW calculations differ by \SIrange{0.15}{0.30}{\electronvolt}, and the spread is larger in compounds with semicore $d$ states. When the core kinetic energy density is added consistently to the pseudopotentials,
this difference drops to \SI{0.02}{\electronvolt} for \rscan\ and \SI{0.06}{\electronvolt} for LAK in $sp$ bonded solids; PAW is also closer to the existing all-electron reference.
Second, under the controlled protocol no functional wins all three corners of the band gap, lattice constant and molecular energies triangle at once. Third, for single-orbital two-electron densities the $\min(1+v_\tau)\geq0$ criterion determines the self-consistent-field collapse of the strongly ultra-nonlocal
meta-GGAs in advance and can be used as a cheap constraint in functional development.
Fourth, when an \rscan\ type exchange form is fitted to three targets, the Pareto front passes very close to \bnrscan; breaking the three-way trade-off requires a component beyond this family. Work in this direction is continuing.

\begin{suppinfo}
The $E(V)$ kinks in the alkali metals (Fig.~S1); the lattice constant method and the Pulay stress (Table~S1--S2); the D3S parameters (Table~S3); the band gaps and lattice constants by material ($E(V)$ and $P(a)=0$; Table~S4--S9).
\end{suppinfo}
\bibliography{refs}

@article{Furness2020,
  author = {Furness, James W. and Kaplan, Aaron D. and Ning, Jinliang and Perdew, John P. and Sun, Jianwei},
  title = {Accurate and Numerically Efficient r$^2$SCAN Meta-Generalized Gradient Approximation},
  journal = {J. Phys. Chem. Lett.}, volume = {11}, pages = {8208--8215}, year = {2020}, doi = {10.1021/acs.jpclett.0c02405}}

@article{Wang2026,
  author = {Wang, Yanyong and Shahi, Chandra and Perdew, John P. and Ruzsinszky, Adrienn},
  title = {Balanced and broadly-normed meta-generalized gradient approximation},
  journal = {arXiv}, eprint = {2609.09034}, year = {2026}}

@article{Adhikari2026,
  author = {Adhikari, Santosh and Parker, Kelsey A. and Osaro, Etinosa and Roy, Swagata and Rocca, Dario},
  title = {Agentic {AI} for Density-Functional Development: Revisiting r$^2$SCAN},
  journal = {arXiv}, eprint = {2609.19419}, year = {2026}}

@article{Lebeda2024,
  author = {Lebeda, Timo and Aschebrock, Thilo and K{\"u}mmel, Stephan},
  title = {Balancing the Contributions to the Gradient Expansion: Accurate Binding and Band Gaps with a Nonempirical Meta-{GGA}},
  journal = {Phys. Rev. Lett.}, volume = {133}, pages = {136402}, year = {2024}, doi = {10.1103/PhysRevLett.133.136402}}

@phdthesis{LebedaThesis,
  author = {Lebeda, Timo},
  title = {Construction Principles for Semilocal Density Functionals with Balanced Nonlocality},
  school = {University of Bayreuth}, year = {2025}}

@article{Sharma2026,
  author = {Sharma, Jeet and Bhattacharjee, Abhishek and Patra, Bikash and Samal, Prasanjit},
  title = {Physically motivated iso-orbital indicator for meta-{GGA} exchange functionals},
  journal = {J. Chem. Phys.}, volume = {165}, pages = {164703}, year = {2026}, doi = {10.1063/5.0353270}, note = {arXiv:2607.17736}}

@article{Scuseria2026,
  author = {Scuseria, Gustavo E.},
  title = {Perspective: The {HSE} Screened Hybrid and the Band Gap Problem: Origins, Impact, and the Contenders},
  journal = {arXiv}, eprint = {2609.23225}, year = {2026}}

@article{Lehtola2018,
  author = {Lehtola, Susi and Steigemann, Conrad and Oliveira, Micael J. T. and Marques, Miguel A. L.},
  title = {Recent developments in libxc --- A comprehensive library of functionals for density functional theory},
  journal = {SoftwareX}, volume = {7}, pages = {1--5}, year = {2018}, doi = {10.1016/j.softx.2017.11.002}}

@article{Meurer2017,
  author = {Meurer, Aaron and others}, title = {{SymPy}: symbolic computing in {Python}},
  journal = {PeerJ Comput. Sci.}, volume = {3}, pages = {e103}, year = {2017}, doi = {10.7717/peerj-cs.103}}

@article{Kresse1996,
  author = {Kresse, G. and Furthm{\"u}ller, J.},
  title = {Efficient iterative schemes for ab initio total-energy calculations using a plane-wave basis set},
  journal = {Phys. Rev. B}, volume = {54}, pages = {11169}, year = {1996}, doi = {10.1103/PhysRevB.54.11169}}

@article{Giannozzi2017,
  author = {Giannozzi, P. and others}, title = {Advanced capabilities for materials modelling with {Quantum ESPRESSO}},
  journal = {J. Phys.: Condens. Matter}, volume = {29}, pages = {465901}, year = {2017}, doi = {10.1088/1361-648X/aa8f79}}

@article{Schlipf2015,
  author = {Schlipf, Martin and Gygi, Fran{\c c}ois},
  title = {Optimization algorithm for the generation of {ONCV} pseudopotentials},
  journal = {Comput. Phys. Commun.}, volume = {196}, pages = {36--44}, year = {2015}, doi = {10.1016/j.cpc.2015.05.011}}

@article{vanSetten2018,
  author = {van Setten, M. J. and others},
  title = {The {PseudoDojo}: Training and grading a 85 element optimized norm-conserving pseudopotential table},
  journal = {Comput. Phys. Commun.}, volume = {226}, pages = {39--54}, year = {2018}, doi = {10.1016/j.cpc.2018.01.012}}

@article{Sun2020,
  author = {Sun, Qiming and others}, title = {Recent developments in the {PySCF} program package},
  journal = {J. Chem. Phys.}, volume = {153}, pages = {024109}, year = {2020}, doi = {10.1063/5.0006074}}

@article{Liang2025,
  author = {Liang, Jiashu and Head-Gordon, Martin},
  title = {Gold-Standard Chemical Database 137 ({GSCDB137}): A Diverse Set of Accurate Energy Differences for Assessing and Developing Density Functionals},
  journal = {J. Chem. Theory Comput.}, volume = {21}, pages = {12601--12621}, year = {2025}, doi = {10.1021/acs.jctc.5c01380}}

@article{Sun2015,
  author = {Sun, Jianwei and Ruzsinszky, Adrienn and Perdew, John P.},
  title = {Strongly Constrained and Appropriately Normed Semilocal Density Functional},
  journal = {Phys. Rev. Lett.}, volume = {115}, pages = {036402}, year = {2015}, doi = {10.1103/PhysRevLett.115.036402}}

@article{Aschebrock2019,
  author = {Aschebrock, Thilo and K{\"u}mmel, Stephan},
  title = {Ultranonlocality and accurate band gaps from a meta-generalized gradient approximation},
  journal = {Phys. Rev. Res.}, volume = {1}, pages = {033082}, year = {2019}, doi = {10.1103/PhysRevResearch.1.033082}}

@article{Neupane2021,
  author = {Neupane, Bimal and Tang, Hong and Nepal, Niraj K. and Adhikari, Santosh and Ruzsinszky, Adrienn},
  title = {Opening band gaps of low-dimensional materials at the meta-{GGA} level of density functional approximations},
  journal = {Phys. Rev. Mater.}, volume = {5}, pages = {063803}, year = {2021}, doi = {10.1103/PhysRevMaterials.5.063803}}

@article{Perdew2017,
  author = {Perdew, John P. and Yang, Weitao and Burke, Kieron and Yang, Zenghui and Gross, Eberhard K. U. and Scheffler, Matthias and Scuseria, Gustavo E. and Henderson, Thomas M. and Zhang, Igor Ying and Ruzsinszky, Adrienn and Peng, Haowei and Sun, Jianwei and Trushin, Egor and G{\"o}rling, Andreas},
  title = {Understanding band gaps of solids in generalized {Kohn--Sham} theory},
  journal = {Proc. Natl. Acad. Sci. U.S.A.}, volume = {114}, pages = {2801}, year = {2017}, doi = {10.1073/pnas.1621352114}}

@article{Yang2016,
  author = {Yang, Zeng-hui and Peng, Haowei and Sun, Jianwei and Perdew, John P.},
  title = {More realistic band gaps from meta-generalized gradient approximations: Only in a generalized {Kohn--Sham} scheme},
  journal = {Phys. Rev. B}, volume = {93}, pages = {205205}, year = {2016}, doi = {10.1103/PhysRevB.93.205205}}

@article{Heyd2003,
  author = {Heyd, Jochen and Scuseria, Gustavo E. and Ernzerhof, Matthias},
  title = {Hybrid functionals based on a screened {Coulomb} potential},
  journal = {J. Chem. Phys.}, volume = {118}, pages = {8207}, year = {2003}, doi = {10.1063/1.1564060}}

@article{Krukau2006,
  author = {Krukau, Aliaksandr V. and Vydrov, Oleg A. and Izmaylov, Artur F. and Scuseria, Gustavo E.},
  title = {Influence of the exchange screening parameter on the performance of screened hybrid functionals},
  journal = {J. Chem. Phys.}, volume = {125}, pages = {224106}, year = {2006}, doi = {10.1063/1.2404663}}

@article{Lehtola2022,
  author = {Lehtola, Susi and Marques, Miguel A. L.},
  title = {Many recent density functionals are numerically ill-behaved},
  journal = {J. Chem. Phys.}, volume = {157}, pages = {174114}, year = {2022}, doi = {10.1063/5.0121187}}

@article{Lebeda2025,
  author = {Lebeda, Timo and K{\"u}mmel, Stephan},
  title = {Meta-{GGA} that describes weak interactions in addition to bond energies and band gaps},
  journal = {Phys. Rev. B}, volume = {111}, pages = {155133}, year = {2025}, doi = {10.1103/PhysRevB.111.155133}}

@article{Borlido2020,
  author = {Borlido, Pedro and Doumont, Jan and Tran, Fabien and Marques, Miguel A. L. and Botti, Silvana},
  title = {Validation of Pseudopotential Calculations for the Electronic Band Gap of Solids},
  journal = {J. Chem. Theory Comput.}, volume = {16}, pages = {3620--3627}, year = {2020}, doi = {10.1021/acs.jctc.0c00214}}

@article{Gareis2026,
  author = {Gareis, Emmi and Schelter, Ingo and K{\"u}mmel, Stephan},
  title = {Pseudopotentials for meta-{GGA} calculations},
  journal = {Phys. Rev. B}, volume = {114}, pages = {165112}, year = {2026}, doi = {10.1103/sc2c-p4qd}}

@article{Yao2017,
  author = {Yao, Yi and Kanai, Yosuke},
  title = {Plane-wave pseudopotential implementation and performance of {SCAN} meta-{GGA} exchange-correlation functional for extended systems},
  journal = {J. Chem. Phys.}, volume = {146}, pages = {224105}, year = {2017}, doi = {10.1063/1.4984939}}

@article{Furness2022,
  author = {Furness, James W. and Kaplan, Aaron D. and Ning, Jinliang and Perdew, John P. and Sun, Jianwei},
  title = {Construction of meta-{GGA} functionals through restoration of exact constraint adherence to regularized {SCAN} functionals},
  journal = {J. Chem. Phys.}, volume = {156}, pages = {034109}, year = {2022}, doi = {10.1063/5.0073623}}

@article{Goerigk2017,
  author = {Goerigk, Lars and Hansen, Andreas and Bauer, Christoph and Ehrlich, Stefan and Najibi, Asim and Grimme, Stefan},
  title = {A look at the density functional theory zoo with the advanced {GMTKN55} database for general main group thermochemistry, kinetics and noncovalent interactions},
  journal = {Phys. Chem. Chem. Phys.}, volume = {19}, pages = {32184--32215}, year = {2017}, doi = {10.1039/C7CP04913G}}

@misc{QE76notes,
  author = {{Quantum ESPRESSO developers}}, title = {Quantum {ESPRESSO} 7.6 release notes},
  howpublished = {Doc/release-notes in the 7.6 distribution, \url{https://gitlab.com/QEF/q-e}}, year = {2026}}

@misc{Libxc710,
  author = {{Libxc developers}}, title = {Libxc 7.1.0},
  howpublished = {\url{https://gitlab.com/libxc/libxc/-/releases}}, year = {2026}}

\clearpage
\setcounter{figure}{0}\setcounter{table}{0}
\renewcommand{\thefigure}{S\arabic{figure}}\renewcommand{\thetable}{S\arabic{table}}
\section*{Supporting Information: How important are the numerical settings? Comparison of the modern meta-GGAs in the same protocol for the band gap, lattice constant and molecular energies}

\section*{S1. $E(V)$ kinks in the alkali metals}
\begin{figure}[h]
\centering
\includegraphics[width=\textwidth]{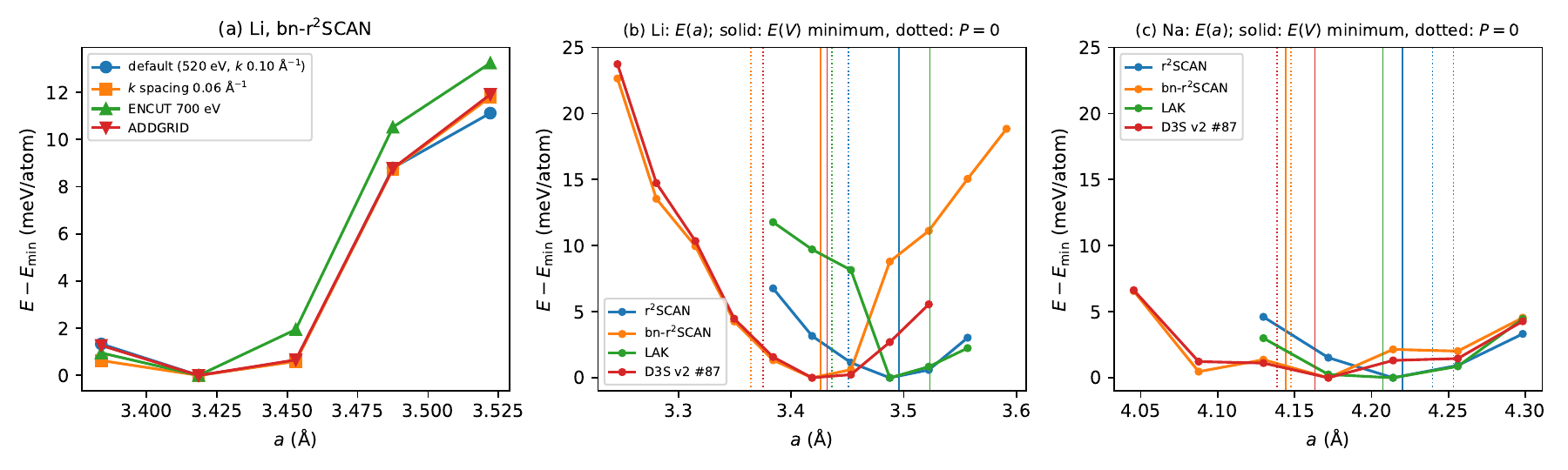}
\caption{(a) bn-r$^2$SCAN energy of bcc Li versus lattice constant for four numerical settings (VASP/PAW). (b, c) Energy
scans for Li and Na with four functionals; vertical lines mark the equilibrium lattice constant from the $E(V)$ minimum
(solid) and from $P(a)=0$ (dotted). The kinks are reproducible and independent of $k$-point density, plane-wave cutoff
and FFT grid.}
\label{fig:alkali}
\end{figure}

Fig.~\ref{fig:alkali}a shows the energy--lattice constant curve of Li with \bnrscan\ for four numerical settings. The jump of about \SI{8}{meV/atom} between $a=3.453$ and
\SI{3.488}{\angstrom} does not change with the $k$-point density, the cutoff energy or the additional FFT grid (ADDGRID); accordingly, it is not a numerical convergence error but originates from the behavior of the functional in this density
region. Fig.~\ref{fig:alkali}b,c shows all the scans: in Li and Na the $E(a)$ curves are kinked at the level of a few meV/atom, and the pressure curves are not monotonic. The $E(V)$ minimum and the $P(a)=0$ root differ by 0.05--\SI{0.09}{\angstrom} (up to 2\%) in these materials. The two Na curves (\bnrscan\ and D3S \#90) are too rough around the minimum to allow a five-point Birch--Murnaghan fit; for these, the fit was made using all the points (marked with $^{r}$ in Table~\ref{tab:si_latt}). For this
reason, the lattice statistics in the main text are given both with and without the alkali metals.

\section*{S2. Lattice constant method and Pulay stress}
In the main text, the equilibrium lattice constants were taken from the $E(V)$ minimum. The $P(a)=0$ root, which is the method of the \bnrscan\ study, contains Pulay stress at \SI{520}{\electronvolt}: $\sim$20 for Cu and $\sim$\SI{7}{kbar} for Ag with \rscan. Table~\ref{tab:si_pulay} shows its effect on the lattice constant: the $E(V)$ minimum is already converged at \SI{520}{\electronvolt} (the difference from \SI{900}{\electronvolt} is $\leq$\SI{0.003}{\angstrom}), whereas the $P(a)=0$ root is 0.010--\SI{0.020}{\angstrom} smaller and approaches the $E(V)$ minimum only at \SI{900}{\electronvolt}. Table~\ref{tab:si_mare} compares the MAREs obtained with the two methods. Outside the alkali metals the differences are at most 0.13\%; the largest difference is in D3S \#93, whose pressure curve contains a kink for Cu. Over the whole LC20 the differences are larger because of the uncertainty of the alkali metals (at most 0.20\%). With both methods the functionals are divided into the same three groups. The $P(a)=0$ values (Table~\ref{tab:si_lattP}--\ref{tab:si_t1lattP}) reproduce the LC20 values in the Supporting Information of the \bnrscan\ study within \SI{0.005}{\angstrom} for \rscan\ and within \SI{0.012}{\angstrom} for \bnrscan\ outside the alkali metals; the largest differences are in the ionic solids (MgO, LiF), where the numerical noise of the pressure ($\pm$3--\SI{5}{kbar}) is most effective. For Li and Na, the \bnrscan\ values in that study (3.453 and \SI{4.229}{\angstrom}) correspond to other points where the pressure reaches zero within a few kbar ($P(3.453)=-0.2$~kbar for Li); this is a direct example of the uncertainty in Section~S1.

\begin{table}
\small
\caption{Lattice-constant MARE (\%) from the $E(V)$ minimum (used in the main text) and from $P(a)=0$ at 520~eV.}
\label{tab:si_mare}
\begin{tabular}{lrrrrrr}
\toprule
 & \multicolumn{2}{c}{LC20} & \multicolumn{2}{c}{LC20, no alkali} & \multicolumn{2}{c}{T1, no alkali} \\
 & $E(V)$ & $P=0$ & $E(V)$ & $P=0$ & $E(V)$ & $P=0$ \\
\midrule
r$^2$SCAN & 0.59 & 0.55 & 0.58 & 0.57 & 0.58 & 0.57 \\
bn-r$^2$SCAN & 0.65 & 0.73 & 0.58 & 0.58 & 0.84 & 0.85 \\
r$^2$SCAN+ & 1.64 & 1.59 & 1.57 & 1.53 & 1.36 & 1.29 \\
LAK & 1.47 & 1.37 & 1.52 & 1.44 & 1.91 & 1.88 \\
D3S v1 \#90 & 0.55 & 0.55 & 0.48 & 0.46 & 0.53 & 0.55 \\
D3S v1 \#93 & 0.56 & 0.77 & 0.46 & 0.59 & 0.68 & 0.69 \\
D3S v2 \#73 & 0.75 & 0.81 & 0.71 & 0.67 & 0.95 & 0.96 \\
D3S v2 \#87 & 0.73 & 0.81 & 0.71 & 0.68 & 0.95 & 0.96 \\
D3S v2 \#106 & 0.69 & 0.80 & 0.72 & 0.69 & 0.90 & 0.89 \\
\bottomrule
\end{tabular}
\end{table}

\begin{table}
\small
\caption{Pulay-stress check: equilibrium lattice constants (\AA) of Cu and Ag at plane-wave cutoffs of 520 and 900~eV.}
\label{tab:si_pulay}
\begin{tabular}{llrrrr}
\toprule
 & & \multicolumn{2}{c}{$E(V)$ minimum} & \multicolumn{2}{c}{$P(a)=0$} \\
 & & 520 eV & 900 eV & 520 eV & 900 eV \\
\midrule
r$^2$SCAN & Cu & 3.579 & 3.579 & 3.560 & 3.576 \\
r$^2$SCAN & Ag & 4.116 & 4.116 & 4.105 & 4.115 \\
LAK & Cu & 3.649 & 3.646 & 3.633 & 3.649 \\
LAK & Ag & 4.262 & 4.265 & 4.245 & 4.264 \\
\bottomrule
\end{tabular}
\end{table}

\section*{S3. D3S parameters}
Table~\ref{tab:si_params} gives the full parameters of the D3S candidates discussed in the text. These values are the values that were transferred directly to libxc in the PySCF and VASP
calculations.

\begin{table}
\footnotesize
\setlength{\tabcolsep}{4pt}
\caption{Parameters of the D3S candidates discussed in the text (as passed to libxc through the external parameter interface; exchange IDs 994 (v1) and 997 (v2), correlation 993 (v1, bn-r\textsuperscript{2}SCAN) and 998 (v2)). For v2 the correlation uses the same $\beta$ as exchange. Values rounded to eight significant digits; full precision is given in the data package.}
\label{tab:si_params}
\begin{tabular}{lrrrrrrr}
\toprule
Candidate & $\beta$ & $c_D$ & $b_D$ & $\kappa$ & $s_w$ & $k_1$ & $c_p$ \\
\midrule
v1 \#90 & -- & 0.44173466 & 2.963516 & 1.0731633 & 1.9975504 & 0.031219419 & -- \\
v1 \#93 & -- & 0.4350052 & 0.71915144 & -0.73580384 & 0.99163747 & 0.059145439 & -- \\
v2 \#73 & 0.95821129 & -0.093041815 & 2.281589 & 0.46571883 & 1.3212277 & 0.075406693 & 0.019261406 \\
v2 \#87 & 0.92674437 & -0.12480498 & 2.75156 & 0.44442293 & 0.94161477 & 0.073763994 & 0.034324304 \\
v2 \#106 & 0.95566033 & -0.087733862 & 2.5076458 & 0.35586321 & 0.912979 & 0.062729269 & 0.15832436 \\
\bottomrule
\end{tabular}
\end{table}

\section*{S4. Material-based results}
Tables~\ref{tab:si_gap}--\ref{tab:si_t1lattP} give the material-based values on which the statistics in the main text are based.
All solid-state calculations were performed with VASP/PAW; the ranges were obtained at the experimental lattice constants, and the lattice constants were obtained from full $E(V)$ scans
(Table~\ref{tab:si_latt}--\ref{tab:si_t1latt}) and, for comparison, from the zero-pressure point $P(a)=0$ (Table~\ref{tab:si_lattP}--\ref{tab:si_t1lattP}).

\begin{table}
\footnotesize
\setlength{\tabcolsep}{3pt}
\caption{SCBG15 band gaps (eV), VASP/PAW at experimental lattice constants.}
\label{tab:si_gap}
\begin{tabular}{lrrrrrrrrrr}
\toprule
Solid & Exp. & r$^2$SCAN & bn & r$^2$SCAN+ & LAK & \#90 & \#93 & v2 \#73 & v2 \#87 & v2 \#106 \\
\midrule
Ge & 0.74 & 0.40 & 0.77 & 0.52 & 0.81 & 0.75 & 0.87 & 0.77 & 0.76 & 0.76 \\
Si & 1.17 & 0.77 & 1.05 & 0.86 & 1.16 & 1.03 & 1.10 & 1.06 & 1.05 & 1.05 \\
InP & 1.42 & 1.15 & 1.46 & 1.49 & 1.70 & 1.44 & 1.47 & 1.47 & 1.46 & 1.49 \\
CdTe & 1.48 & 1.27 & 1.57 & 1.69 & 1.47 & 1.54 & 1.61 & 1.57 & 1.56 & 1.60 \\
GaAs & 1.52 & 1.00 & 1.41 & 1.28 & 1.48 & 1.37 & 1.47 & 1.41 & 1.39 & 1.41 \\
AlSb & 1.69 & 1.46 & 1.60 & 1.74 & 1.64 & 1.60 & 1.65 & 1.60 & 1.60 & 1.62 \\
CdSe & 1.73 & 1.12 & 1.42 & 1.55 & 1.50 & 1.39 & 1.44 & 1.43 & 1.41 & 1.45 \\
AlAs & 2.23 & 1.79 & 2.01 & 2.14 & 2.15 & 1.98 & 2.05 & 2.02 & 2.01 & 2.04 \\
GaP & 2.35 & 1.86 & 2.10 & 2.11 & 2.25 & 2.05 & 2.14 & 2.11 & 2.10 & 2.12 \\
ZnTe & 2.39 & 1.82 & 2.11 & 2.24 & 2.08 & 2.08 & 2.15 & 2.11 & 2.10 & 2.13 \\
SiC & 2.42 & 1.75 & 1.88 & 2.04 & 2.21 & 1.87 & 1.92 & 1.89 & 1.90 & 1.92 \\
AlP & 2.50 & 1.91 & 2.16 & 2.23 & 2.37 & 2.12 & 2.19 & 2.18 & 2.17 & 2.19 \\
BeTe & 2.80 & 2.33 & 2.49 & 2.67 & 2.52 & 2.49 & 2.55 & 2.50 & 2.49 & 2.52 \\
ZnSe & 2.82 & 1.87 & 2.17 & 2.33 & 2.35 & 2.14 & 2.19 & 2.19 & 2.17 & 2.21 \\
ZnS & 3.72 & 2.66 & 2.91 & 3.13 & 3.15 & 2.88 & 2.93 & 2.93 & 2.91 & 2.95 \\
\bottomrule
\end{tabular}
\end{table}
\begin{table}
\footnotesize
\setlength{\tabcolsep}{3pt}
\caption{T1 test-set band gaps (eV).}
\label{tab:si_t1gap}
\begin{tabular}{lrrrrrrrrrr}
\toprule
Solid & Exp. & r$^2$SCAN & bn & r$^2$SCAN+ & LAK & \#90 & \#93 & v2 \#73 & v2 \#87 & v2 \#106 \\
\midrule
InAs & 0.35 & 0.22 & 0.58 & 0.56 & 0.70 & 0.53 & 0.59 & 0.60 & 0.58 & 0.60 \\
GaSb & 0.73 & 0.53 & 0.91 & 0.75 & 0.78 & 0.87 & 0.96 & 0.91 & 0.89 & 0.90 \\
BP & 2.00 & 1.44 & 1.67 & 1.52 & 1.77 & 1.67 & 1.73 & 1.67 & 1.66 & 1.67 \\
CeO2 & 3.00 & 2.22 & 2.29 & 2.28 & 2.31 & 2.31 & 2.31 & 2.28 & 2.28 & 2.29 \\
SrTiO3 & 3.25 & 2.29 & 2.47 & 2.45 & 2.50 & 2.53 & 2.51 & 2.46 & 2.45 & 2.48 \\
c-BN & 6.40 & 4.99 & 5.25 & 5.30 & 5.51 & 5.24 & 5.32 & 5.26 & 5.26 & 5.28 \\
\bottomrule
\end{tabular}
\end{table}
\begin{table}
\footnotesize
\setlength{\tabcolsep}{3pt}
\caption{LC20 equilibrium lattice constants (\AA) from the minimum of $E(V)$ (third-order Birch--Murnaghan fit to the five points around the discrete minimum; used in all main-text statistics). $^{r}$: rough $E(V)$ curve, fitted to all points (see Section S1).}
\label{tab:si_latt}
\begin{tabular}{lrrrrrrrrrr}
\toprule
Solid & Exp. & r$^2$SCAN & bn & r$^2$SCAN+ & LAK & \#90 & \#93 & v2 \#73 & v2 \#87 & v2 \#106 \\
\midrule
Li & 3.453 & 3.495 & 3.426 & 3.525 & 3.523 & 3.466 & 3.420 & 3.429 & 3.432 & 3.430 \\
C & 3.553 & 3.563 & 3.553 & 3.574 & 3.579 & 3.547 & 3.547 & 3.556 & 3.557 & 3.556 \\
Cu & 3.595 & 3.579 & 3.603 & 3.593 & 3.649 & 3.588 & 3.588 & 3.609 & 3.607 & 3.601 \\
Rh & 3.794 & 3.806 & 3.818 & 3.810 & 3.872 & 3.799 & 3.808 & 3.825 & 3.825 & 3.819 \\
Pd & 3.876 & 3.909 & 3.918 & 3.929 & 4.024 & 3.882 & 3.897 & 3.931 & 3.933 & 3.922 \\
LiF & 3.972 & 3.987 & 3.969 & 4.017 & 3.991 & 3.960 & 3.965 & 3.973 & 3.973 & 3.975 \\
Al & 4.018 & 3.987 & 3.983 & 3.985 & 3.982 & 3.977 & 3.974 & 3.985 & 3.985 & 3.982 \\
Ag & 4.062 & 4.116 & 4.135 & 4.156 & 4.262 & 4.086 & 4.110 & 4.152 & 4.152 & 4.140 \\
MgO & 4.189 & 4.196 & 4.192 & 4.217 & 4.205 & 4.185 & 4.182 & 4.195 & 4.196 & 4.195 \\
Na & 4.214 & 4.220 & 4.144$^{r}$ & 4.319 & 4.207 & 4.134$^{r}$ & 4.126 & 4.153 & 4.163 & 4.224 \\
SiC & 4.346 & 4.355 & 4.338 & 4.368 & 4.367 & 4.332 & 4.330 & 4.341 & 4.342 & 4.342 \\
NaF & 4.582 & 4.575 & 4.558 & 4.623 & 4.545 & 4.551 & 4.555 & 4.560 & 4.560 & 4.553 \\
Ba & 4.995 & 5.074 & 5.109 & 5.284 & 5.159 & 5.106 & 5.104 & 5.115 & 5.112 & 5.127 \\
LiCl & 5.070 & 5.093 & 5.085 & 5.168 & 5.110 & 5.069 & 5.075 & 5.095 & 5.095 & 5.100 \\
Si & 5.421 & 5.440 & 5.431 & 5.468 & 5.463 & 5.419 & 5.422 & 5.436 & 5.436 & 5.435 \\
Ca & 5.553 & 5.580 & 5.566 & 5.693 & 5.577 & 5.576 & 5.554 & 5.567 & 5.569 & 5.584 \\
NaCl & 5.569 & 5.597 & 5.578 & 5.684 & 5.560 & 5.585 & 5.570 & 5.581 & 5.582 & 5.590 \\
GaAs & 5.640 & 5.669 & 5.677 & 5.703 & 5.761 & 5.630 & 5.646 & 5.694 & 5.693 & 5.682 \\
Ge & 5.644 & 5.679 & 5.662 & 5.711 & 5.773 & 5.605 & 5.624 & 5.684 & 5.685 & 5.672 \\
Sr & 6.045 & 6.108 & 6.102 & 6.286 & 6.125 & 6.116 & 6.081 & 6.105 & 6.106 & 6.128 \\
\bottomrule
\end{tabular}
\end{table}
\begin{table}
\footnotesize
\setlength{\tabcolsep}{3pt}
\caption{T1 test-set lattice constants (\AA) from $E(V)$, as in Table~\ref{tab:si_latt}.}
\label{tab:si_t1latt}
\begin{tabular}{lrrrrrrrrrr}
\toprule
Solid & Exp. & r$^2$SCAN & bn & r$^2$SCAN+ & LAK & \#90 & \#93 & v2 \#73 & v2 \#87 & v2 \#106 \\
\midrule
W & 3.162 & 3.173 & 3.178 & 3.181 & 3.207 & 3.166 & 3.172 & 3.183 & 3.183 & 3.180 \\
c-BN & 3.615 & 3.615 & 3.602 & 3.624 & 3.628 & 3.597 & 3.595 & 3.605 & 3.606 & 3.605 \\
SrTiO3 & 3.905 & 3.915 & 3.930 & 3.937 & 3.948 & 3.921 & 3.924 & 3.934 & 3.933 & 3.932 \\
Au & 4.065 & 4.131 & 4.144 & 4.164 & 4.253 & 4.103 & 4.124 & 4.158 & 4.160 & 4.150 \\
BP & 4.538 & 4.533 & 4.523 & 4.551 & 4.555 & 4.514 & 4.516 & 4.527 & 4.528 & 4.528 \\
Pb & 4.905 & 4.998 & 5.018 & 5.061 & 5.204 & 4.954 & 4.985 & 5.037 & 5.040 & 5.028 \\
K & 5.225 & 5.352 & 5.319 & 5.571 & 5.279 & 5.380 & 5.322 & 5.313 & 5.316 & 5.352 \\
CeO2 & 5.412 & 5.439 & 5.454 & 5.475 & 5.498 & 5.435 & 5.443 & 5.461 & 5.461 & 5.459 \\
CaF2 & 5.464 & 5.459 & 5.454 & 5.510 & 5.465 & 5.440 & 5.443 & 5.459 & 5.460 & 5.462 \\
BaO & 5.539 & 5.586 & 5.612 & 5.645 & 5.641 & 5.594 & 5.603 & 5.620 & 5.619 & 5.619 \\
Cs & 6.045 & 6.256 & 6.257 & 6.667 & 6.170 & 6.343 & 6.273 & 6.251 & 6.254 & 6.314 \\
GaSb & 6.096 & 6.136 & 6.148 & 6.184 & 6.262 & 6.099 & 6.121 & 6.165 & 6.165 & 6.154 \\
KCl & 6.293 & 6.297 & 6.293 & 6.417 & 6.237 & 6.320 & 6.288 & 6.292 & 6.292 & 6.308 \\
\bottomrule
\end{tabular}
\end{table}
\begin{table}
\footnotesize
\setlength{\tabcolsep}{3pt}
\caption{LC20 lattice constants (\AA) from the zero of the computed pressure, $P(a)=0$ (the protocol of the bn-r$^2$SCAN study); not Pulay-corrected (see Methods and Section S2).}
\label{tab:si_lattP}
\begin{tabular}{lrrrrrrrrrr}
\toprule
Solid & Exp. & r$^2$SCAN & bn & r$^2$SCAN+ & LAK & \#90 & \#93 & v2 \#73 & v2 \#87 & v2 \#106 \\
\midrule
Li & 3.453 & 3.451 & 3.364 & 3.518 & 3.436 & 3.413 & 3.354 & 3.370 & 3.375 & 3.377 \\
C & 3.553 & 3.563 & 3.552 & 3.573 & 3.578 & 3.546 & 3.546 & 3.555 & 3.556 & 3.555 \\
Cu & 3.595 & 3.560 & 3.586 & 3.569 & 3.633 & 3.577 & 3.523 & 3.591 & 3.588 & 3.581 \\
Rh & 3.794 & 3.805 & 3.817 & 3.808 & 3.871 & 3.798 & 3.807 & 3.824 & 3.825 & 3.818 \\
Pd & 3.876 & 3.912 & 3.919 & 3.930 & 4.016 & 3.884 & 3.899 & 3.932 & 3.933 & 3.923 \\
LiF & 3.972 & 3.977 & 3.962 & 4.009 & 3.984 & 3.951 & 3.959 & 3.972 & 3.972 & 3.974 \\
Al & 4.018 & 3.988 & 3.984 & 3.986 & 3.983 & 3.978 & 3.975 & 3.986 & 3.985 & 3.983 \\
Ag & 4.062 & 4.105 & 4.124 & 4.144 & 4.245 & 4.074 & 4.098 & 4.141 & 4.141 & 4.129 \\
MgO & 4.189 & 4.195 & 4.191 & 4.215 & 4.204 & 4.184 & 4.182 & 4.194 & 4.194 & 4.194 \\
Na & 4.214 & 4.240 & 4.148 & 4.315 & 4.253 & 4.150 & 4.134 & 4.136 & 4.138 & 4.154 \\
SiC & 4.346 & 4.355 & 4.338 & 4.368 & 4.367 & 4.331 & 4.329 & 4.341 & 4.342 & 4.341 \\
NaF & 4.582 & 4.572 & 4.552 & 4.615 & 4.542 & 4.565 & 4.547 & 4.553 & 4.553 & 4.559 \\
Ba & 4.995 & 5.074 & 5.108 & 5.285 & 5.157 & 5.106 & 5.103 & 5.114 & 5.112 & 5.128 \\
LiCl & 5.070 & 5.089 & 5.086 & 5.165 & 5.105 & 5.079 & 5.070 & 5.091 & 5.091 & 5.096 \\
Si & 5.421 & 5.440 & 5.431 & 5.468 & 5.462 & 5.419 & 5.422 & 5.436 & 5.436 & 5.435 \\
Ca & 5.553 & 5.574 & 5.549 & 5.681 & 5.575 & 5.548 & 5.537 & 5.558 & 5.562 & 5.574 \\
NaCl & 5.569 & 5.595 & 5.569 & 5.678 & 5.559 & 5.582 & 5.556 & 5.573 & 5.574 & 5.581 \\
GaAs & 5.640 & 5.670 & 5.683 & 5.702 & 5.767 & 5.638 & 5.651 & 5.699 & 5.698 & 5.687 \\
Ge & 5.644 & 5.677 & 5.667 & 5.707 & 5.775 & 5.608 & 5.625 & 5.689 & 5.689 & 5.677 \\
Sr & 6.045 & 6.105 & 6.098 & 6.285 & 6.123 & 6.116 & 6.080 & 6.099 & 6.101 & 6.124 \\
\bottomrule
\end{tabular}
\end{table}
\begin{table}
\footnotesize
\setlength{\tabcolsep}{3pt}
\caption{T1 test-set lattice constants (\AA) from $P(a)=0$, as in Table~\ref{tab:si_lattP}.}
\label{tab:si_t1lattP}
\begin{tabular}{lrrrrrrrrrr}
\toprule
Solid & Exp. & r$^2$SCAN & bn & r$^2$SCAN+ & LAK & \#90 & \#93 & v2 \#73 & v2 \#87 & v2 \#106 \\
\midrule
W & 3.162 & 3.173 & 3.178 & 3.181 & 3.207 & 3.166 & 3.172 & 3.183 & 3.183 & 3.180 \\
c-BN & 3.615 & 3.613 & 3.600 & 3.623 & 3.626 & 3.594 & 3.593 & 3.603 & 3.604 & 3.603 \\
SrTiO3 & 3.905 & 3.913 & 3.929 & 3.935 & 3.944 & 3.920 & 3.922 & 3.932 & 3.932 & 3.931 \\
Au & 4.065 & 4.127 & 4.139 & 4.158 & 4.252 & 4.102 & 4.121 & 4.152 & 4.154 & 4.144 \\
BP & 4.538 & 4.532 & 4.522 & 4.550 & 4.554 & 4.513 & 4.515 & 4.526 & 4.527 & 4.527 \\
Pb & 4.905 & 4.993 & 5.013 & 5.058 & 5.193 & 4.954 & 4.980 & 5.034 & 5.036 & 5.024 \\
K & 5.225 & 5.335 & 5.308 & 5.534 & 5.268 & 5.366 & 5.311 & 5.301 & 5.304 & 5.337 \\
CeO2 & 5.412 & 5.435 & 5.451 & 5.470 & 5.493 & 5.432 & 5.440 & 5.458 & 5.459 & 5.456 \\
CaF2 & 5.464 & 5.452 & 5.449 & 5.502 & 5.461 & 5.435 & 5.437 & 5.454 & 5.455 & 5.457 \\
BaO & 5.539 & 5.583 & 5.611 & 5.643 & 5.639 & 5.593 & 5.602 & 5.618 & 5.617 & 5.617 \\
Cs & 6.045 & 6.247 & 6.260 & 6.611 & 6.149 & 6.343 & 6.276 & 6.253 & 6.256 & 6.318 \\
GaSb & 6.096 & 6.137 & 6.160 & 6.183 & 6.264 & 6.116 & 6.130 & 6.175 & 6.174 & 6.164 \\
KCl & 6.293 & 6.290 & 6.288 & 6.408 & 6.230 & 6.315 & 6.284 & 6.288 & 6.288 & 6.304 \\
\bottomrule
\end{tabular}
\end{table}
\end{document}